\documentclass[10pt,aps,twocolumn,superscriptaddress,nofootinbib,floatfix]{revtex4-2}
\usepackage{amsmath,amssymb,amsfonts} 
\usepackage{xcolor}
\usepackage{graphicx}                
\usepackage{dcolumn}                 
\usepackage[caption=false, position=top]{subfig}
\usepackage[
  colorlinks=true,
  linkcolor=red,
  citecolor=blue,
  urlcolor=blue
]{hyperref}                           

\begin{document}

\title{Chiral Phonons Revealed by Scattering Intensity Asymmetry}

\author{Abdelmajid Elmahjoubi}
 \email{abdelmajid.elmahjoubi@cea.fr}
 \affiliation{Laboratoire L\'eon Brillouin, CEA-CNRS, Universit\'e Paris-Saclay, CEA Saclay, 91191 Gif-sur-Yvette, France}

\author{Nikolaos Biniskos}
\email{n.biniskos@fz-juelich.de}
\affiliation{Forschungszentrum J\"{u}lich GmbH, J\"{u}lich Centre for Neutron Science (JCNS) at Institut Laue Langevin (ILL), 71 Avenue des Martyrs, F-38000 Grenoble, France}
\affiliation{Universit\'e Grenoble Alpes, CEA, IRIG, MEM, MDN, F-38000 Grenoble, France}

\author{Mechthild Enderle}
\affiliation{Institut Laue-Langevin, 71 Avenue des Martyrs,
38042 Grenoble Cedex 9, France}

\author{Alexandre Ivanov}
\affiliation{Institut Laue-Langevin, 71 Avenue des Martyrs,
38042 Grenoble Cedex 9, France}

\author{Ursula Bengaard Hansen}
\affiliation{Institut Laue-Langevin, 71 Avenue des Martyrs,
38042 Grenoble Cedex 9, France}

\author{Philippe Bourges}
 \affiliation{Laboratoire L\'eon Brillouin, CEA-CNRS, Universit\'e Paris-Saclay, CEA Saclay, 91191 Gif-sur-Yvette, France}

\author{Beno\^{i}t Fauqu\'e}
\email{benoit.fauque@espci.fr}
\affiliation{Laboratoire de Physique et d’Etude de Matériaux (CNRS)
ESPCI Paris, Université PSL, 75005 Paris, France
}

\date{\today}

\begin{abstract}

In quantum systems, the energy spectrum does not fully characterize an eigenstate: properties such as chirality and topology can instead be encoded in its wave function. Chiral phonons provide a particularly neat example, as their handedness is encoded in their eigenvectors rather than in their energies. Here, we demonstrate that this chiral character is revealed in the one-phonon inelastic neutron scattering intensity. In chiral, non-magnetic tellurium, phonons at opposite but equivalent wave vectors $\pm q$, exhibit markedly different neutron-scattering intensities despite having similar energies within the same Brillouin zone. {\textit{Ab initio}} density functional theory calculations show that the momentum dependence of this asymmetry follows the phonon angular momentum, while its sign is set by the pseudo-angular momentum, establishing a direct correspondence between the neutron scattering intensity and the chiral character of the phonon eigenvectors. The momentum-dependent intensity asymmetry provides a sensitive signature of chiral phonon wavefunctions and opens a route to investigating chiral and topological phonons in a broad range of materials.
\end{abstract}

\maketitle

\subsection{Introduction} 

Wave-function properties that the energy spectrum cannot capture underlie phenomena ranging from anomalous Hall transport \cite{Nagaosa2010} to topological edge states \cite{Hasan2010,Armitage2018}. A hallmark example is the Berry curvature of topological bands, a gauge-invariant quantity determined by the phase structure of the eigenstates rather than by their energies. The same holds for chiral phonons: their handedness is the sense of rotation of the atoms, determined by the complex polarization eigenvectors, and it is invisible in the dispersion. Yet directly accessing such wave-function properties experimentally, particularly across the entire Brillouin zone (BZ), remains a major challenge.

Chiral phonons are collective vibrational modes of crystals in which atoms follow circular or elliptical trajectories, and carry a nonzero angular momentum (AM) \cite{Juraschek2025}. Signatures of their rotational atomic motion have been identified in various systems using circularly polarized optical probes \cite{Zhu2018,Ishito2023,Ishito2023Te,Spirito2024,che2025}. The selection rules of these probes are governed by the pseudo-angular momentum (PAM), a discrete quantum number originating from a phase change of a wavefunction acquired by a rotation operation \cite{zhang2022chiral}, but does not directly access their AM, which is a continuous quantity. Moreover, the small photon momentum restricts these measurements to phonons near high-symmetry points. Resonant inelastic x-ray scattering (RIXS) extended these studies to finite momenta \cite{Ueda2023,Ueda2025}, but with a limited energy resolution and for selected momentum transfers. With the notable exception of a recent study of acoustic modes \cite{Sun2026}, momentum-resolved measurements of chiral phonons, particularly of optical modes, remain scarce. A general approach probing their wavefunction character throughout the BZ with high energy resolution is therefore highly desirable for understanding the microscopic origin of chiral-phonon contributions to thermal transport \cite{Hamada2018,Ohe2024}, thermoelectric transport \cite{Nabei2026}, and magnetization \cite{Ren2021,luo2023,Zhang2025}.

Here, we demonstrate that inelastic neutron scattering (INS) provides access to the chiral character of phonon wavefunctions through their scattering intensity. Elemental tellurium can serve as a prototypical platform for this study: its chiral crystal structure hosts chiral phonons, while selected branches carry a nontrivial topological invariant \cite{ZhangTiantian2023}. We first observe a giant asymmetry in the one-phonon spectral weight distribution (up to 87\%) between opposite wave-vectors within the same BZ, despite the absence of any corresponding asymmetry in the phonon dispersion. Extending this measurement across the BZ, and combining it with \textit{ab initio} calculations based on density functional theory (DFT), we show that the momentum dependence of the scattering asymmetry closely tracks that of the calculated phonon AM, while its sign is directly linked to the PAM of the underlying phonons. Beyond tellurium, our results establish INS as a general, momentum- and energy-resolved probe of phonon AM, across the entire BZ and in a wide range of materials.

\subsection{Results}

\begin{figure}[htbp]
  \centering
  \subfloat{%
    \includegraphics[width=0.35\textwidth]{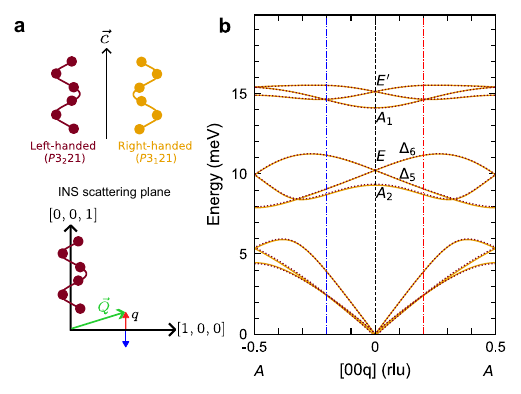}%
  }
    \hfill
  \subfloat{
     \centering
    \includegraphics[width=0.35\textwidth]{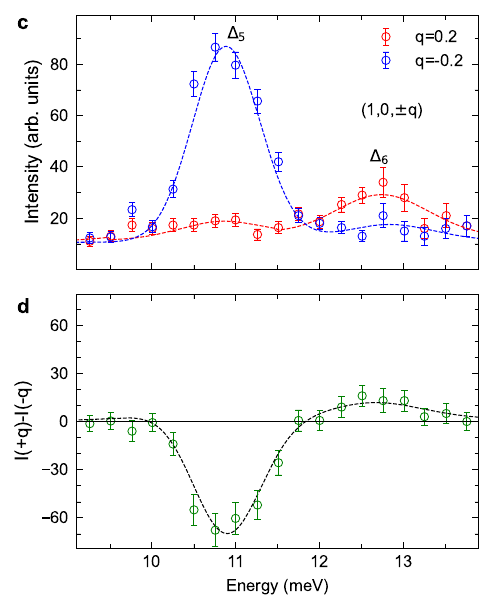}%
  }
  \caption{\label{fig:disp_curve_spectra} \textbf{Theoretical dispersion curve and experimental INS spectra along the helical $c$-axis.} \textbf{(a)} Schematic representation of left- and right-handed helical axes in the top panel, and the INS scattering plane for a left-handed helical axis in the bottom panel. \textbf{(b)} Phonon dispersion curves for left-handed (dashed lines) and right-handed (solid lines) crystals calculated via DFT. Both enantiomorphs have the same phonon spectrum (the dashed and solid lines overlap). \textbf{(c)} Unpolarized INS spectra at $\mathbf{Q}=(1,0,\pm0.2)$ for optical modes $\Delta_5$ and $\Delta_6$ measured at 2 K. Dashed lines indicate fits considering experimental resolution. The error bars indicate one standard deviation (square root of the neutron counts). \textbf{(d)} Raw intensity difference between opposite wave-vectors. The dashed line shows the difference of the fits.}
\end{figure}

Single crystal trigonal Te is a unary chiral crystal. It has two enantiomorphic structures with right- and left-handed helices (R- and L-Te), belonging to the space groups $P3_121$ and $P3_221$, respectively (Fig. \ref{fig:disp_curve_spectra}a). The primitive unit cell contains three atoms, giving rise to nine phonon branches. The irreducible representation of the phonon modes at the $\Gamma$ point decomposes into $\Gamma_{\mathrm{acoustic}} = A_2 + E$ and $\Gamma_{\mathrm{optical}} = A_1 + A_2 + E + E'$. The $E$ and $E'$ modes are doubly degenerate at $\Gamma$ and correspond to double-Weyl phonons carrying a nontrivial Chern number with $|C|=2$, protected by the three-fold screw symmetry and time-reversal symmetry~\cite{ZhangTiantian2023}.
Along the $c^{*}$ direction ($\Gamma$--A), the doubly degenerate $E$ and $E'$ modes split into pairs of branches with opposite circular polarizations, as observed by circularly polarized Raman scattering near the $\Gamma$ point~\cite{Ishito2023Te}. Although the two enantiomorphs possess opposite helicity, their phonon dispersions are identical and preserve momentum reciprocity ($E(\mathbf{q}) = E(-\mathbf{q})$, with $\mathbf{q}$ being the wave vector) due to time-reversal symmetry, consistent with our DFT calculations (Fig.~\ref{fig:disp_curve_spectra}b). The phonon spectrum alone can therefore not distinguish the handedness of the crystal.

Time-reversal symmetry nevertheless makes the eigenvectors of the phonons at $+\mathbf{q}$ and $-\mathbf{q}$ complex conjugates, $\boldsymbol{\epsilon}(-\mathbf{q})=\boldsymbol{\epsilon}^{*}(\mathbf{q})$, so that they carry opposite AM.To go beyond dispersion curves, we therefore focus on the INS intensity, which is governed by the eigenvectors through the dynamical structure factor $S(\mathbf{Q},E)$ \cite{Lovesey1984}. We compare the phonons intensity at $\pm\mathbf{q}$ within the same Brillouin zone. Measurements were performed as a function of momentum transfer $\mathbf{Q}$ and energy $E$ on the thermal triple-axis spectrometers IN20 and IN8 at the Institut Laue-Langevin (ILL), Grenoble, France, using a single crystal of elemental Te. The crystal was oriented such that $\mathbf{Q}=(H,0,L)$ is accessible within the scattering plane, with $L$ along the helical $c$ axis. Details of the spectrometer configurations, experimental conditions and sample are given in the Methods. The measured phonon frequencies agree well with previous work on Te~\cite{Powell1975} (see SM, Section~A).

Figure~\ref{fig:disp_curve_spectra}c shows the measured intensities \(I(\pm q)\) of the two transverse branches \(\Delta_5\) and \(\Delta_6\), which belong to $E$-symmetry and carry opposite AM, at \(\mathbf{Q}=(1,0,\pm q)\), with \(q=0.2\), together with their difference \(I(+q)-I(-q)\) (Fig.~\ref{fig:disp_curve_spectra}d). The corresponding phonon modes therefore have identical energies, and the two momentum transfers \(\mathbf{Q}=(1,0,+ 0.2)\) and \(\mathbf{Q}=(1,0,- 0.2)\) are equivalent under two-fold rotational symmetry $2_{110}$. Nevertheless, we observe a pronounced intensity asymmetry, with opposite signs for the two branches. This shows that for chiral phonons, $S(\mathbf{Q},E)$ becomes sensitive to the rotational sense of the phonon polarization around the helical axis, leading to differences in spectral weight distribution. To quantify the asymmetry, we define $A(q) = [I(+q) - I(-q)]/[I(+q) + I(-q)]$. Applying the same definition to the fitted peak amplitudes, which are free of the background contribution, we obtain $A=+87\%$ for the $\Delta_5$ mode and $A=-66\%$ for the $\Delta_6$ mode.

\begin{figure*}[htbp]
  \centering
  \setcounter{subfigure}{0}%
  \subfloat{%
    \includegraphics[width=0.32\textwidth]{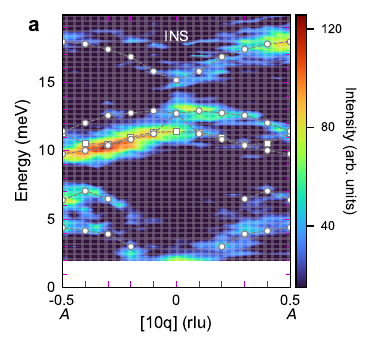}%
  }
  \hfill
  \setcounter{subfigure}{2}%
  \subfloat{%
    \includegraphics[width=0.32\textwidth]{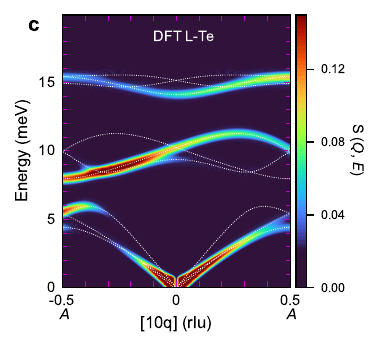}%
  }
  \hfill
  \setcounter{subfigure}{4}%
  \subfloat{%
    \includegraphics[width=0.32\textwidth]{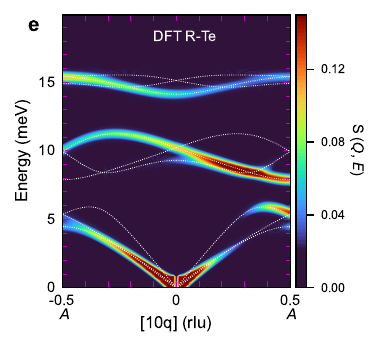}%
  }
  \hfill
  \setcounter{subfigure}{1}%
  \subfloat{%
    \includegraphics[width=0.32\textwidth]{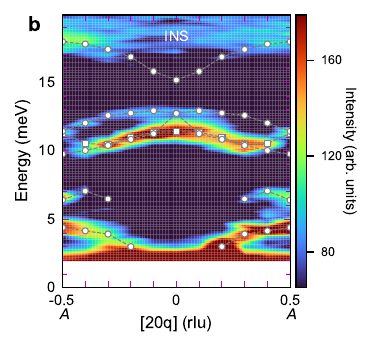}%
  }
  \hfill
  \setcounter{subfigure}{3}%
  \subfloat{%
    \includegraphics[width=0.32\textwidth]{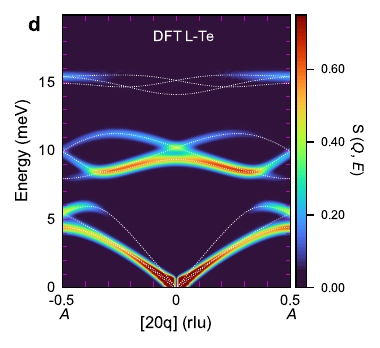}%
  }
  \hfill
  \setcounter{subfigure}{5}%
  \subfloat{%
    \includegraphics[width=0.32\textwidth]{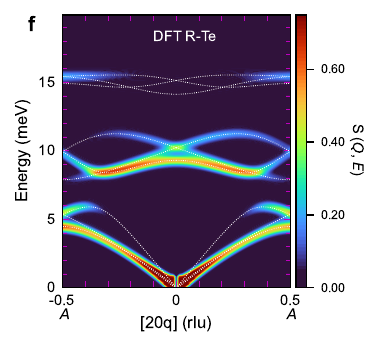}%
  }
  \caption{\label{fig:colormap} \textbf{Experimental versus simulated INS spectra along the $\Gamma \rightarrow \text{A}$ direction at $2\text{ K}$}. Top panels show the $(1,0,0)$ Brillouin zone, and bottom panels show $(2,0,0)$. (a)-(b) Experimental INS spectra. (c)-(d) Simulated INS spectra of L-Te. (e)-(f)  Simulated INS spectra of R-Te.  The color maps show the experimental and simulated INS intensities. In the $(1,0,0)$ zone, the experimental INS intensity map closely follows the simulated $S(\mathbf{Q},E)$ for L-Te, but not for R-Te, demonstrating that the crystallographic chirality is directly encoded in the momentum dependence of the INS intensity.}
\end{figure*}

We next investigate the momentum dependence of this asymmetry by measuring the INS intensity throughout the BZ along the helical $c$-axis. Figure \ref{fig:colormap} shows the experimental INS intensity maps together with the simulated $S(\mathbf{Q},E)$ acquired in the (1,0,0) and (2,0,0) Brillouin zones. In the (1,0,0) zone, the intensity asymmetry is observed over a broad range of wave vectors for both acoustic and optical branches (Fig. \ref{fig:colormap}a). In contrast, the asymmetry is substantially weaker in the (2,0,0) zone (Fig. \ref{fig:colormap}b), demonstrating that the effect depends strongly on the BZ centers. A comparison of the measured spectral weight distributions with DFT calculations for both enantiomorphs shows good agreement with L-Te (Fig. \ref{fig:colormap}c-d), whereas
the simulated spectral weight asymmetry for R-Te has the opposite sign (Fig. \ref{fig:colormap}e-f). The calculations predict that the intensity asymmetry reverses sign between the two structural enantiomorphs, consistent with its sensitivity to the handedness of the crystal.

\begin{figure*}[htbp]
  \centering
  \subfloat{%
    \includegraphics[width=0.6\columnwidth]{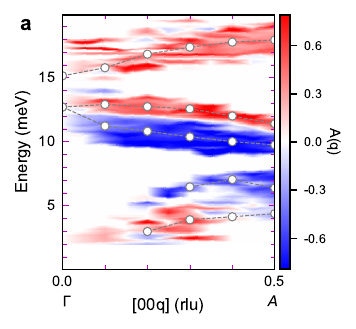}%
  }
  \hfill
  \subfloat{%
    \includegraphics[width=0.6\columnwidth]{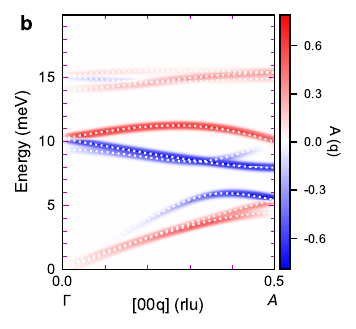}%
  }
  \hfill
  \subfloat{%
    \includegraphics[width=0.6\columnwidth]{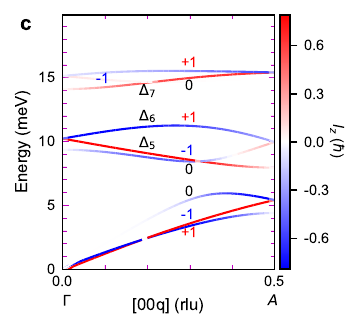}%
  }
    \hfill
  \subfloat{%
    \includegraphics[width=0.2\columnwidth]{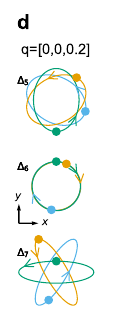}%
  }
\caption{\label{fig:comparaison} \textbf{Comparison of scattering asymmetry and phonon angular momentum along the helical $c$-axis of L-Te.} \textbf{(a)} Experimental and \textbf{(b)} simulated INS intensity asymmetry extracted at $\mathbf{Q}=(1,0,\pm q)$. \textbf{(c)} Calculated AM along c-axis ($l_z$). The labels (0, $\pm$1) denote the PAM values. Note that AM and PAM carry opposite signs. \textbf{(d)} Calculated phonon displacements of the three Te atoms for optical modes $\Delta_5$, $\Delta_6$, and $\Delta_7$ at $\mathbf{q}=(0,0,0.2)$.
  }
\end{figure*}

The measured modes exhibiting intensity asymmetry involve atomic rotations in the $xy$ plane and carry AM along the $c$ axis. It is therefore worth comparing how the momentum dependence of $A(q)$, including both its magnitude and sign, links to the phonon AM. To do so, we compare in Fig.~\ref{fig:comparaison} the experimental and simulated spectral weight asymmetry $A(q)$ with the calculated AM and eigenvectors. This comparison is meaningful because both the INS intensity and the AM are governed by the same underlying eigenvectors. Explicitly, AM for mode $\nu$ at wave vector $\vec{q}$,  denoted as $l_{\vec{q},\nu}$, is given by: \begin{equation} l_{\vec{q},\nu} = \sum_{j} 2 \hbar \operatorname{Re}\left(\epsilon_{\vec{q},\nu}^{j}\right) \times \operatorname{Im}\left(\epsilon_{\vec{q},\nu}^{j}\right) \label{equ:ang_momentum} \end{equation} where $j$ runs over all atoms in the unit cell, and $\epsilon_{\vec{q},\nu}^{j}$ is the phonon eigenvector. In the $(1,0,0)$ zone, where $A(q)$ is strongest, the optical modes $\Delta_5$ and $\Delta_6$ at $q=[0,0,\pm0.2]$ carry large AM along c-axis ($l_z$) and exhibit pronounced intensity asymmetries, consistent with their predominantly circular atomic motion, as illustrated in Fig.\ref{fig:comparaison}d. In contrast, the $\Delta_7$ mode exhibits more elliptical atomic motion, carries small AM, and shows only a weak asymmetry. These three modes therefore provide a simple illustration of the correlation between the circularity of the atomic motion, AM, and the amplitude of the asymmetry. More generally, the momentum dependence of the intensity asymmetry closely follows that of the calculated AM across both acoustic and optical branches. This correspondence reveals a direct connection between the neutron scattering intensity and the AM carried by chiral phonons. Comparing their signs reveals a mode-dependent relationship. For phonon modes originating from the $A$ symmetry, $A(q)$ and AM have the same sign. In contrast, for modes originating from the $E$ symmetry, their signs are opposite. This sign reversal likely stems from PAM, which equals $0$ for $A$ symmetry and $\pm 1$ for $E$ symmetry. 

To evaluate how the BZ, AM, and PAM govern the behavior of $A(q)$, we derived a simplified expression for the Te structure factor $F(\pm q)$ for a transverse scattering geometry near $\boldsymbol{Q} = (H,0,\pm q)$, which probes modes with in-plane atomic displacements (see SM, Section C for the full derivation). This expression separates the contributions of these three parameters. First, the Te atomic position along the helical axis imparts an $H$-dependence on $\vert{}F(\pm q)\vert{}$ that maximizes the spectral weight asymmetry for odd values of $H$. This accounts for the prominent asymmetry at $(1,0,0)$, its near-absence at $(2,0,0)$, and its sign reversal between $H=1$ and $H=3$. Second, the spectral weight asymmetry reaches its maximum for fully circular modes and vanishes for linear motion, explaining the large $A(q)$ observed for modes with high AM. Third, the sign of the asymmetry is governed by the PAM value, which takes values of $0$ and $\pm 1$ for Te. A non-zero PAM value induces an asymmetry reversal, consistent with the observed sign change of $A(q)$ between the $A$ and $E$ symmetries.

\subsection{Discussion}

 The central result of this work is that the chiral character of phonon wave functions can be directly probed through their momentum-dependent scattering intensity. We observed pronounced intensity asymmetry between opposite wave vectors, whose amplitude scales with the phonon AM, reaching a maximum for fully circular modes and whose sign is governed by the PAM. Combined with its reversal between crystallographic enantiomorphs, this systematic momentum dependence provides a clear fingerprint of the underlying chiral eigenvectors. While these findings establish that both AM and PAM are directly encoded in the one-phonon scattering cross section, the precise microscopic pathway connecting them calls for further theoretical investigation.

Our results connect to recent demonstrations that momentum-resolved scattering can reveal phonon wave function character beyond the phonon dispersion. Inelastic X-ray scattering (IXS) has revealed the winding of phonon spectral weight associated with Dirac-like crossings in graphite~\cite{Andriushin2023}, while INS has been proposed as a means to determine the Chern number of topological phonon band crossings~\cite{Jin2022}. These studies highlight the sensitivity of phonon scattering to the structure of the underlying eigenvectors. Here, we show that this sensitivity can be used to identify the chiral character of phonons through a pronounced momentum asymmetry in the scattering intensity, even though the dispersion itself is identical at opposite wave vectors within the BZ. Although demonstrated here with INS, the underlying mechanism is not specific to neutrons. In elemental Te, where the unit cell contains only one atomic species, the one-phonon IXS cross section is likewise sensitive to the phonon eigenvectors, so the intensity asymmetry identified here should also be accessible by high-resolution IXS. Both INS and high-resolution IXS can provide an energy resolution of order $1$ meV, substantially better than the $\sim20$ meV resolution typically achieved in RIXS, allowing individual phonon branches to be resolved more clearly. Moreover, unlike Raman, IR, and RIXS measurements \cite{Zhu2018,Ishito2023,Ishito2023Te,Spirito2024,Ueda2023,Ueda2025}, which require polarization-resolved detection to access the phonon angular momentum, the chiral signature identified here is already encoded in the intensity measured with unpolarized neutrons. 

Our results also point to a broader connection between the INS intensity asymmetry, phonon chirality, and phonon topology, two properties that coexist in Weyl phonons \cite{ZhangTiantian2025review}. In elemental Te, chirality and topology are intrinsically entangled: the $E$ and $E'$ branches probed here carry a nontrivial Chern number, and Te has served as a case study relating the Chern number of Weyl phonons to their PAM \cite{ZhangTiantian2023}. More generally, the dynamical structure factor has recently been shown to encode the bosonic quantum geometric tensor, with topological signatures identified for phonons in BaPtGe and for magnons in Gd \cite{Li2021,wu2026}. Momentum-resolved neutron scattering may therefore offer a route to probing chiral and topological wave functions of phonons and magnons across a broad class of materials \cite{che2025,Yang2025,Bao2026,ZhangTiantian2025,Yang2026,ZhangTiantian2025review}.

\section*{Data availability}
Experimental INS data are available at Ref.~\cite{data_IN20,data_IN8}. The remaining simulation datasets of this work are available upon request to the corresponding authors.

\bibliography{biblio.bib}

\begin{thebibliography}{41}%
\makeatletter
\providecommand \@ifxundefined [1]{%
 \@ifx{#1\undefined}
}%
\providecommand \@ifnum [1]{%
 \ifnum #1\expandafter \@firstoftwo
 \else \expandafter \@secondoftwo
 \fi
}%
\providecommand \@ifx [1]{%
 \ifx #1\expandafter \@firstoftwo
 \else \expandafter \@secondoftwo
 \fi
}%
\providecommand \natexlab [1]{#1}%
\providecommand \enquote  [1]{``#1''}%
\providecommand \bibnamefont  [1]{#1}%
\providecommand \bibfnamefont [1]{#1}%
\providecommand \citenamefont [1]{#1}%
\providecommand \href@noop [0]{\@secondoftwo}%
\providecommand \href [0]{\begingroup \@sanitize@url \@href}%
\providecommand \@href[1]{\@@startlink{#1}\@@href}%
\providecommand \@@href[1]{\endgroup#1\@@endlink}%
\providecommand \@sanitize@url [0]{\catcode `\\12\catcode `\$12\catcode
  `\&12\catcode `\#12\catcode `\^12\catcode `\_12\catcode `\%12\relax}%
\providecommand \@@startlink[1]{}%
\providecommand \@@endlink[0]{}%
\providecommand \url  [0]{\begingroup\@sanitize@url \@url }%
\providecommand \@url [1]{\endgroup\@href {#1}{\urlprefix }}%
\providecommand \urlprefix  [0]{URL }%
\providecommand \Eprint [0]{\href }%
\providecommand \doibase [0]{https://doi.org/}%
\providecommand \selectlanguage [0]{\@gobble}%
\providecommand \bibinfo  [0]{\@secondoftwo}%
\providecommand \bibfield  [0]{\@secondoftwo}%
\providecommand \translation [1]{[#1]}%
\providecommand \BibitemOpen [0]{}%
\providecommand \bibitemStop [0]{}%
\providecommand \bibitemNoStop [0]{.\EOS\space}%
\providecommand \EOS [0]{\spacefactor3000\relax}%
\providecommand \BibitemShut  [1]{\csname bibitem#1\endcsname}%
\let\auto@bib@innerbib\@empty
\bibitem [{\citenamefont {Nagaosa}\ \emph {et~al.}(2010)\citenamefont
  {Nagaosa}, \citenamefont {Sinova}, \citenamefont {Onoda}, \citenamefont
  {MacDonald},\ and\ \citenamefont {Ong}}]{Nagaosa2010}%
  \BibitemOpen
  \bibfield  {author} {\bibinfo {author} {\bibfnamefont {N.}~\bibnamefont
  {Nagaosa}}, \bibinfo {author} {\bibfnamefont {J.}~\bibnamefont {Sinova}},
  \bibinfo {author} {\bibfnamefont {S.}~\bibnamefont {Onoda}}, \bibinfo
  {author} {\bibfnamefont {A.~H.}\ \bibnamefont {MacDonald}},\ and\ \bibinfo
  {author} {\bibfnamefont {N.~P.}\ \bibnamefont {Ong}},\ }\bibfield  {title}
  {\bibinfo {title} {{Anomalous Hall effect}},\ }\href
  {https://doi.org/10.1103/RevModPhys.82.1539} {\bibfield  {journal} {\bibinfo
  {journal} {Rev. Mod. Phys.}\ }\textbf {\bibinfo {volume} {82}},\ \bibinfo
  {pages} {1539} (\bibinfo {year} {2010})}\BibitemShut {NoStop}%
\bibitem [{\citenamefont {Hasan}\ and\ \citenamefont {Kane}(2010)}]{Hasan2010}%
  \BibitemOpen
  \bibfield  {author} {\bibinfo {author} {\bibfnamefont {M.~Z.}\ \bibnamefont
  {Hasan}}\ and\ \bibinfo {author} {\bibfnamefont {C.~L.}\ \bibnamefont
  {Kane}},\ }\bibfield  {title} {\bibinfo {title} {{Colloquium: Topological
  insulators}},\ }\href {https://doi.org/10.1103/RevModPhys.82.3045} {\bibfield
   {journal} {\bibinfo  {journal} {Rev. Mod. Phys.}\ }\textbf {\bibinfo
  {volume} {82}},\ \bibinfo {pages} {3045} (\bibinfo {year}
  {2010})}\BibitemShut {NoStop}%
\bibitem [{\citenamefont {Armitage}\ \emph {et~al.}(2018)\citenamefont
  {Armitage}, \citenamefont {Mele},\ and\ \citenamefont
  {Vishwanath}}]{Armitage2018}%
  \BibitemOpen
  \bibfield  {author} {\bibinfo {author} {\bibfnamefont {N.~P.}\ \bibnamefont
  {Armitage}}, \bibinfo {author} {\bibfnamefont {E.~J.}\ \bibnamefont {Mele}},\
  and\ \bibinfo {author} {\bibfnamefont {A.}~\bibnamefont {Vishwanath}},\
  }\bibfield  {title} {\bibinfo {title} {{Weyl and Dirac semimetals in
  three-dimensional solids}},\ }\href
  {https://doi.org/10.1103/RevModPhys.90.015001} {\bibfield  {journal}
  {\bibinfo  {journal} {Rev. Mod. Phys.}\ }\textbf {\bibinfo {volume} {90}},\
  \bibinfo {pages} {015001} (\bibinfo {year} {2018})}\BibitemShut {NoStop}%
\bibitem [{\citenamefont {Juraschek}\ \emph {et~al.}(2025)\citenamefont
  {Juraschek}, \citenamefont {Geilhufe}, \citenamefont {Zhu}, \citenamefont
  {Basini}, \citenamefont {Baum}, \citenamefont {Baydin}, \citenamefont
  {Chaudhary}, \citenamefont {Fechner}, \citenamefont {Flebus}, \citenamefont
  {Grissonnanche}, \citenamefont {Kirilyuk}, \citenamefont {Lemeshko},
  \citenamefont {Maehrlein}, \citenamefont {Mignolet}, \citenamefont
  {Murakami}, \citenamefont {Niu}, \citenamefont {Nowak}, \citenamefont
  {Romao}, \citenamefont {Rostami}, \citenamefont {Satoh}, \citenamefont
  {Spaldin}, \citenamefont {Ueda},\ and\ \citenamefont
  {Zhang}}]{Juraschek2025}%
  \BibitemOpen
  \bibfield  {author} {\bibinfo {author} {\bibfnamefont {D.~M.}\ \bibnamefont
  {Juraschek}}, \bibinfo {author} {\bibfnamefont {R.~M.}\ \bibnamefont
  {Geilhufe}}, \bibinfo {author} {\bibfnamefont {H.}~\bibnamefont {Zhu}},
  \bibinfo {author} {\bibfnamefont {M.}~\bibnamefont {Basini}}, \bibinfo
  {author} {\bibfnamefont {P.}~\bibnamefont {Baum}}, \bibinfo {author}
  {\bibfnamefont {A.}~\bibnamefont {Baydin}}, \bibinfo {author} {\bibfnamefont
  {S.}~\bibnamefont {Chaudhary}}, \bibinfo {author} {\bibfnamefont
  {M.}~\bibnamefont {Fechner}}, \bibinfo {author} {\bibfnamefont
  {B.}~\bibnamefont {Flebus}}, \bibinfo {author} {\bibfnamefont
  {G.}~\bibnamefont {Grissonnanche}}, \bibinfo {author} {\bibfnamefont {A.~I.}\
  \bibnamefont {Kirilyuk}}, \bibinfo {author} {\bibfnamefont {M.}~\bibnamefont
  {Lemeshko}}, \bibinfo {author} {\bibfnamefont {S.~F.}\ \bibnamefont
  {Maehrlein}}, \bibinfo {author} {\bibfnamefont {M.}~\bibnamefont {Mignolet}},
  \bibinfo {author} {\bibfnamefont {S.}~\bibnamefont {Murakami}}, \bibinfo
  {author} {\bibfnamefont {Q.}~\bibnamefont {Niu}}, \bibinfo {author}
  {\bibfnamefont {U.}~\bibnamefont {Nowak}}, \bibinfo {author} {\bibfnamefont
  {C.~P.}\ \bibnamefont {Romao}}, \bibinfo {author} {\bibfnamefont
  {H.}~\bibnamefont {Rostami}}, \bibinfo {author} {\bibfnamefont
  {T.}~\bibnamefont {Satoh}}, \bibinfo {author} {\bibfnamefont {N.~A.}\
  \bibnamefont {Spaldin}}, \bibinfo {author} {\bibfnamefont {H.}~\bibnamefont
  {Ueda}},\ and\ \bibinfo {author} {\bibfnamefont {L.}~\bibnamefont {Zhang}},\
  }\bibfield  {title} {\bibinfo {title} {{Chiral phonons}},\ }\href
  {https://doi.org/10.1038/s41567-025-03001-9} {\bibfield  {journal} {\bibinfo
  {journal} {Nature Physics}\ }\textbf {\bibinfo {volume} {21}},\ \bibinfo
  {pages} {1532} (\bibinfo {year} {2025})}\BibitemShut {NoStop}%
\bibitem [{\citenamefont {Zhu}\ \emph {et~al.}(2018)\citenamefont {Zhu},
  \citenamefont {Yi}, \citenamefont {Li}, \citenamefont {Xiao}, \citenamefont
  {Zhang}, \citenamefont {Yang}, \citenamefont {Kaindl}, \citenamefont {Li},
  \citenamefont {Wang},\ and\ \citenamefont {Zhang}}]{Zhu2018}%
  \BibitemOpen
  \bibfield  {author} {\bibinfo {author} {\bibfnamefont {H.}~\bibnamefont
  {Zhu}}, \bibinfo {author} {\bibfnamefont {J.}~\bibnamefont {Yi}}, \bibinfo
  {author} {\bibfnamefont {M.-Y.}\ \bibnamefont {Li}}, \bibinfo {author}
  {\bibfnamefont {J.}~\bibnamefont {Xiao}}, \bibinfo {author} {\bibfnamefont
  {L.}~\bibnamefont {Zhang}}, \bibinfo {author} {\bibfnamefont {C.-W.}\
  \bibnamefont {Yang}}, \bibinfo {author} {\bibfnamefont {R.~A.}\ \bibnamefont
  {Kaindl}}, \bibinfo {author} {\bibfnamefont {L.-J.}\ \bibnamefont {Li}},
  \bibinfo {author} {\bibfnamefont {Y.}~\bibnamefont {Wang}},\ and\ \bibinfo
  {author} {\bibfnamefont {X.}~\bibnamefont {Zhang}},\ }\bibfield  {title}
  {\bibinfo {title} {{Observation of chiral phonons}},\ }\href
  {https://doi.org/10.1126/science.aar2711} {\bibfield  {journal} {\bibinfo
  {journal} {Science}\ }\textbf {\bibinfo {volume} {359}},\ \bibinfo {pages}
  {579} (\bibinfo {year} {2018})}\BibitemShut {NoStop}%
\bibitem [{\citenamefont {Ishito}\ \emph
  {et~al.}(2023{\natexlab{a}})\citenamefont {Ishito}, \citenamefont {Mao},
  \citenamefont {Kousaka}, \citenamefont {Togawa}, \citenamefont {Iwasaki},
  \citenamefont {Zhang}, \citenamefont {Murakami}, \citenamefont {Kishine},\
  and\ \citenamefont {Satoh}}]{Ishito2023}%
  \BibitemOpen
  \bibfield  {author} {\bibinfo {author} {\bibfnamefont {K.}~\bibnamefont
  {Ishito}}, \bibinfo {author} {\bibfnamefont {H.}~\bibnamefont {Mao}},
  \bibinfo {author} {\bibfnamefont {Y.}~\bibnamefont {Kousaka}}, \bibinfo
  {author} {\bibfnamefont {Y.}~\bibnamefont {Togawa}}, \bibinfo {author}
  {\bibfnamefont {S.}~\bibnamefont {Iwasaki}}, \bibinfo {author} {\bibfnamefont
  {T.}~\bibnamefont {Zhang}}, \bibinfo {author} {\bibfnamefont
  {S.}~\bibnamefont {Murakami}}, \bibinfo {author} {\bibfnamefont {J.-i.}\
  \bibnamefont {Kishine}},\ and\ \bibinfo {author} {\bibfnamefont
  {T.}~\bibnamefont {Satoh}},\ }\bibfield  {title} {\bibinfo {title} {{Truly
  chiral phonons in $\alpha$-HgS}},\ }\href
  {https://doi.org/10.1038/s41567-022-01790-x} {\bibfield  {journal} {\bibinfo
  {journal} {Nature Physics}\ }\textbf {\bibinfo {volume} {19}},\ \bibinfo
  {pages} {35} (\bibinfo {year} {2023}{\natexlab{a}})}\BibitemShut {NoStop}%
\bibitem [{\citenamefont {Ishito}\ \emph
  {et~al.}(2023{\natexlab{b}})\citenamefont {Ishito}, \citenamefont {Mao},
  \citenamefont {Kobayashi}, \citenamefont {Kousaka}, \citenamefont {Togawa},
  \citenamefont {Kusunose}, \citenamefont {Kishine},\ and\ \citenamefont
  {Satoh}}]{Ishito2023Te}%
  \BibitemOpen
  \bibfield  {author} {\bibinfo {author} {\bibfnamefont {K.}~\bibnamefont
  {Ishito}}, \bibinfo {author} {\bibfnamefont {H.}~\bibnamefont {Mao}},
  \bibinfo {author} {\bibfnamefont {K.}~\bibnamefont {Kobayashi}}, \bibinfo
  {author} {\bibfnamefont {Y.}~\bibnamefont {Kousaka}}, \bibinfo {author}
  {\bibfnamefont {Y.}~\bibnamefont {Togawa}}, \bibinfo {author} {\bibfnamefont
  {H.}~\bibnamefont {Kusunose}}, \bibinfo {author} {\bibfnamefont {J.-i.}\
  \bibnamefont {Kishine}},\ and\ \bibinfo {author} {\bibfnamefont
  {T.}~\bibnamefont {Satoh}},\ }\bibfield  {title} {\bibinfo {title} {{Chiral
  phonons: circularly polarized Raman spectroscopy and ab initio calculations
  in a chiral crystal tellurium}},\ }\href
  {https://doi.org/https://doi.org/10.1002/chir.23544} {\bibfield  {journal}
  {\bibinfo  {journal} {Chirality}\ }\textbf {\bibinfo {volume} {35}},\
  \bibinfo {pages} {338} (\bibinfo {year} {2023}{\natexlab{b}})}\BibitemShut
  {NoStop}%
\bibitem [{\citenamefont {Spirito}\ \emph {et~al.}(2024)\citenamefont
  {Spirito}, \citenamefont {Marras},\ and\ \citenamefont
  {Martín-García}}]{Spirito2024}%
  \BibitemOpen
  \bibfield  {author} {\bibinfo {author} {\bibfnamefont {D.}~\bibnamefont
  {Spirito}}, \bibinfo {author} {\bibfnamefont {S.}~\bibnamefont {Marras}},\
  and\ \bibinfo {author} {\bibfnamefont {B.}~\bibnamefont {Martín-García}},\
  }\bibfield  {title} {\bibinfo {title} {{Lattice dynamics in chiral tellurium
  by linear and circularly polarized Raman spectroscopy: crystal orientation
  and handedness}},\ }\href {https://doi.org/10.1039/d3tc04333a} {\bibfield
  {journal} {\bibinfo  {journal} {Journal of Materials Chemistry C}\ }\textbf
  {\bibinfo {volume} {12}},\ \bibinfo {pages} {2544} (\bibinfo {year}
  {2024})}\BibitemShut {NoStop}%
\bibitem [{\citenamefont {Che}\ \emph {et~al.}(2025)\citenamefont {Che},
  \citenamefont {Liang}, \citenamefont {Cui}, \citenamefont {Li}, \citenamefont
  {Lu}, \citenamefont {Sang}, \citenamefont {Li}, \citenamefont {Dong},
  \citenamefont {Zhao}, \citenamefont {Zhang}, \citenamefont {Sun},
  \citenamefont {Jiang}, \citenamefont {Liu}, \citenamefont {Jin},
  \citenamefont {Zhang},\ and\ \citenamefont {Yang}}]{che2025}%
  \BibitemOpen
  \bibfield  {author} {\bibinfo {author} {\bibfnamefont {M.}~\bibnamefont
  {Che}}, \bibinfo {author} {\bibfnamefont {J.}~\bibnamefont {Liang}}, \bibinfo
  {author} {\bibfnamefont {Y.}~\bibnamefont {Cui}}, \bibinfo {author}
  {\bibfnamefont {H.}~\bibnamefont {Li}}, \bibinfo {author} {\bibfnamefont
  {B.}~\bibnamefont {Lu}}, \bibinfo {author} {\bibfnamefont {W.}~\bibnamefont
  {Sang}}, \bibinfo {author} {\bibfnamefont {X.}~\bibnamefont {Li}}, \bibinfo
  {author} {\bibfnamefont {X.}~\bibnamefont {Dong}}, \bibinfo {author}
  {\bibfnamefont {L.}~\bibnamefont {Zhao}}, \bibinfo {author} {\bibfnamefont
  {S.}~\bibnamefont {Zhang}}, \bibinfo {author} {\bibfnamefont
  {T.}~\bibnamefont {Sun}}, \bibinfo {author} {\bibfnamefont {W.}~\bibnamefont
  {Jiang}}, \bibinfo {author} {\bibfnamefont {E.}~\bibnamefont {Liu}}, \bibinfo
  {author} {\bibfnamefont {F.}~\bibnamefont {Jin}}, \bibinfo {author}
  {\bibfnamefont {T.}~\bibnamefont {Zhang}},\ and\ \bibinfo {author}
  {\bibfnamefont {L.}~\bibnamefont {Yang}},\ }\bibfield  {title} {\bibinfo
  {title} {{Magnetic Order Induced Chiral Phonons in a Ferromagnetic Weyl
  Semimetal}},\ }\href {https://doi.org/10.1103/PhysRevLett.134.196906}
  {\bibfield  {journal} {\bibinfo  {journal} {Phys. Rev. Lett.}\ }\textbf
  {\bibinfo {volume} {134}},\ \bibinfo {pages} {196906} (\bibinfo {year}
  {2025})}\BibitemShut {NoStop}%
\bibitem [{\citenamefont {Zhang}\ and\ \citenamefont
  {Murakami}(2022)}]{zhang2022chiral}%
  \BibitemOpen
  \bibfield  {author} {\bibinfo {author} {\bibfnamefont {T.}~\bibnamefont
  {Zhang}}\ and\ \bibinfo {author} {\bibfnamefont {S.}~\bibnamefont
  {Murakami}},\ }\bibfield  {title} {\bibinfo {title} {{Chiral phonons and
  pseudoangular momentum in nonsymmorphic systems}},\ }\href
  {https://doi.org/10.1103/PhysRevResearch.4.L012024} {\bibfield  {journal}
  {\bibinfo  {journal} {Phys. Rev. Res.}\ }\textbf {\bibinfo {volume} {4}},\
  \bibinfo {pages} {L012024} (\bibinfo {year} {2022})}\BibitemShut {NoStop}%
\bibitem [{\citenamefont {Ueda}\ \emph {et~al.}(2023)\citenamefont {Ueda},
  \citenamefont {Garc{\'i}a-Fern{\'a}ndez}, \citenamefont {Agrestini},
  \citenamefont {Romao}, \citenamefont {van~den Brink}, \citenamefont
  {Spaldin}, \citenamefont {Zhou},\ and\ \citenamefont {Staub}}]{Ueda2023}%
  \BibitemOpen
  \bibfield  {author} {\bibinfo {author} {\bibfnamefont {H.}~\bibnamefont
  {Ueda}}, \bibinfo {author} {\bibfnamefont {M.}~\bibnamefont
  {Garc{\'i}a-Fern{\'a}ndez}}, \bibinfo {author} {\bibfnamefont
  {S.}~\bibnamefont {Agrestini}}, \bibinfo {author} {\bibfnamefont {C.~P.}\
  \bibnamefont {Romao}}, \bibinfo {author} {\bibfnamefont {J.}~\bibnamefont
  {van~den Brink}}, \bibinfo {author} {\bibfnamefont {N.~A.}\ \bibnamefont
  {Spaldin}}, \bibinfo {author} {\bibfnamefont {K.-J.}\ \bibnamefont {Zhou}},\
  and\ \bibinfo {author} {\bibfnamefont {U.}~\bibnamefont {Staub}},\ }\bibfield
   {title} {\bibinfo {title} {{Chiral phonons in quartz probed by X-rays}},\
  }\href {https://doi.org/10.1038/s41586-023-06016-5} {\bibfield  {journal}
  {\bibinfo  {journal} {Nature}\ }\textbf {\bibinfo {volume} {618}},\ \bibinfo
  {pages} {946} (\bibinfo {year} {2023})}\BibitemShut {NoStop}%
\bibitem [{\citenamefont {Ueda}\ \emph {et~al.}(2025)\citenamefont {Ueda},
  \citenamefont {Nag}, \citenamefont {Romao}, \citenamefont
  {Garc{\'i}a-Fern{\'a}ndez}, \citenamefont {Zhou},\ and\ \citenamefont
  {Staub}}]{Ueda2025}%
  \BibitemOpen
  \bibfield  {author} {\bibinfo {author} {\bibfnamefont {H.}~\bibnamefont
  {Ueda}}, \bibinfo {author} {\bibfnamefont {A.}~\bibnamefont {Nag}}, \bibinfo
  {author} {\bibfnamefont {C.~P.}\ \bibnamefont {Romao}}, \bibinfo {author}
  {\bibfnamefont {M.}~\bibnamefont {Garc{\'i}a-Fern{\'a}ndez}}, \bibinfo
  {author} {\bibfnamefont {K.-J.}\ \bibnamefont {Zhou}},\ and\ \bibinfo
  {author} {\bibfnamefont {U.}~\bibnamefont {Staub}},\ }\bibfield  {title}
  {\bibinfo {title} {{Chiral phonons in polar LiNbO$_3$}},\ }\href
  {https://doi.org/10.1038/s41467-025-66911-5} {\bibfield  {journal} {\bibinfo
  {journal} {Nature Communications}\ }\textbf {\bibinfo {volume} {17}},\
  \bibinfo {pages} {212} (\bibinfo {year} {2025})}\BibitemShut {NoStop}%
\bibitem [{\citenamefont {Sun}\ \emph {et~al.}(2026)\citenamefont {Sun},
  \citenamefont {Hou}, \citenamefont {Said}, \citenamefont {Pei}, \citenamefont
  {Ma}, \citenamefont {Tian},\ and\ \citenamefont {Li}}]{Sun2026}%
  \BibitemOpen
  \bibfield  {author} {\bibinfo {author} {\bibfnamefont {Q.}~\bibnamefont
  {Sun}}, \bibinfo {author} {\bibfnamefont {S.}~\bibnamefont {Hou}}, \bibinfo
  {author} {\bibfnamefont {A.~H.}\ \bibnamefont {Said}}, \bibinfo {author}
  {\bibfnamefont {Y.}~\bibnamefont {Pei}}, \bibinfo {author} {\bibfnamefont
  {J.}~\bibnamefont {Ma}}, \bibinfo {author} {\bibfnamefont {W.}~\bibnamefont
  {Tian}},\ and\ \bibinfo {author} {\bibfnamefont {C.}~\bibnamefont {Li}},\
  }\bibfield  {title} {\bibinfo {title} {{Momentum-Resolved Direct Observation
  of Chiral Phonons in Elemental Tellurium}},\ }\href
  {https://doi.org/10.1103/5cks-j4ht} {\bibfield  {journal} {\bibinfo
  {journal} {Phys. Rev. Lett.}\ }\textbf {\bibinfo {volume} {136}},\ \bibinfo
  {pages} {246101} (\bibinfo {year} {2026})}\BibitemShut {NoStop}%
\bibitem [{\citenamefont {Hamada}\ \emph {et~al.}(2018)\citenamefont {Hamada},
  \citenamefont {Minamitani}, \citenamefont {Hirayama},\ and\ \citenamefont
  {Murakami}}]{Hamada2018}%
  \BibitemOpen
  \bibfield  {author} {\bibinfo {author} {\bibfnamefont {M.}~\bibnamefont
  {Hamada}}, \bibinfo {author} {\bibfnamefont {E.}~\bibnamefont {Minamitani}},
  \bibinfo {author} {\bibfnamefont {M.}~\bibnamefont {Hirayama}},\ and\
  \bibinfo {author} {\bibfnamefont {S.}~\bibnamefont {Murakami}},\ }\bibfield
  {title} {\bibinfo {title} {{Phonon Angular Momentum Induced by the
  Temperature Gradient}},\ }\href
  {https://doi.org/10.1103/PhysRevLett.121.175301} {\bibfield  {journal}
  {\bibinfo  {journal} {Phys. Rev. Lett.}\ }\textbf {\bibinfo {volume} {121}},\
  \bibinfo {pages} {175301} (\bibinfo {year} {2018})}\BibitemShut {NoStop}%
\bibitem [{\citenamefont {Ohe}\ \emph {et~al.}(2024)\citenamefont {Ohe},
  \citenamefont {Shishido}, \citenamefont {Kato}, \citenamefont {Utsumi},
  \citenamefont {Matsuura},\ and\ \citenamefont {Togawa}}]{Ohe2024}%
  \BibitemOpen
  \bibfield  {author} {\bibinfo {author} {\bibfnamefont {K.}~\bibnamefont
  {Ohe}}, \bibinfo {author} {\bibfnamefont {H.}~\bibnamefont {Shishido}},
  \bibinfo {author} {\bibfnamefont {M.}~\bibnamefont {Kato}}, \bibinfo {author}
  {\bibfnamefont {S.}~\bibnamefont {Utsumi}}, \bibinfo {author} {\bibfnamefont
  {H.}~\bibnamefont {Matsuura}},\ and\ \bibinfo {author} {\bibfnamefont
  {Y.}~\bibnamefont {Togawa}},\ }\bibfield  {title} {\bibinfo {title}
  {{Chirality-Induced Selectivity of Phonon Angular Momenta in Chiral Quartz
  Crystals}},\ }\href {https://doi.org/10.1103/PhysRevLett.132.056302}
  {\bibfield  {journal} {\bibinfo  {journal} {Phys. Rev. Lett.}\ }\textbf
  {\bibinfo {volume} {132}},\ \bibinfo {pages} {056302} (\bibinfo {year}
  {2024})}\BibitemShut {NoStop}%
\bibitem [{\citenamefont {Nabei}\ \emph {et~al.}(2026)\citenamefont {Nabei},
  \citenamefont {Yang}, \citenamefont {Sun}, \citenamefont {Jones},
  \citenamefont {Mai}, \citenamefont {Wang}, \citenamefont {Bodin},
  \citenamefont {Pandey}, \citenamefont {Wang}, \citenamefont {Xiong},
  \citenamefont {Comstock}, \citenamefont {Ewing}, \citenamefont {Bingen},
  \citenamefont {Sun}, \citenamefont {Smirnov}, \citenamefont {Zhang},
  \citenamefont {Hoffmann}, \citenamefont {Rao}, \citenamefont {Hu},
  \citenamefont {Vardeny}, \citenamefont {Yan}, \citenamefont {Li},
  \citenamefont {Zhou}, \citenamefont {Liu},\ and\ \citenamefont
  {Sun}}]{Nabei2026}%
  \BibitemOpen
  \bibfield  {author} {\bibinfo {author} {\bibfnamefont {Y.}~\bibnamefont
  {Nabei}}, \bibinfo {author} {\bibfnamefont {C.}~\bibnamefont {Yang}},
  \bibinfo {author} {\bibfnamefont {H.}~\bibnamefont {Sun}}, \bibinfo {author}
  {\bibfnamefont {H.}~\bibnamefont {Jones}}, \bibinfo {author} {\bibfnamefont
  {T.}~\bibnamefont {Mai}}, \bibinfo {author} {\bibfnamefont {T.}~\bibnamefont
  {Wang}}, \bibinfo {author} {\bibfnamefont {R.}~\bibnamefont {Bodin}},
  \bibinfo {author} {\bibfnamefont {B.}~\bibnamefont {Pandey}}, \bibinfo
  {author} {\bibfnamefont {Z.}~\bibnamefont {Wang}}, \bibinfo {author}
  {\bibfnamefont {Y.}~\bibnamefont {Xiong}}, \bibinfo {author} {\bibfnamefont
  {A.~H.}\ \bibnamefont {Comstock}}, \bibinfo {author} {\bibfnamefont
  {B.}~\bibnamefont {Ewing}}, \bibinfo {author} {\bibfnamefont
  {J.}~\bibnamefont {Bingen}}, \bibinfo {author} {\bibfnamefont
  {R.}~\bibnamefont {Sun}}, \bibinfo {author} {\bibfnamefont {D.}~\bibnamefont
  {Smirnov}}, \bibinfo {author} {\bibfnamefont {W.}~\bibnamefont {Zhang}},
  \bibinfo {author} {\bibfnamefont {A.}~\bibnamefont {Hoffmann}}, \bibinfo
  {author} {\bibfnamefont {R.}~\bibnamefont {Rao}}, \bibinfo {author}
  {\bibfnamefont {M.}~\bibnamefont {Hu}}, \bibinfo {author} {\bibfnamefont
  {Z.~V.}\ \bibnamefont {Vardeny}}, \bibinfo {author} {\bibfnamefont
  {B.}~\bibnamefont {Yan}}, \bibinfo {author} {\bibfnamefont {X.}~\bibnamefont
  {Li}}, \bibinfo {author} {\bibfnamefont {J.}~\bibnamefont {Zhou}}, \bibinfo
  {author} {\bibfnamefont {J.}~\bibnamefont {Liu}},\ and\ \bibinfo {author}
  {\bibfnamefont {D.}~\bibnamefont {Sun}},\ }\bibfield  {title} {\bibinfo
  {title} {{Orbital Seebeck effect induced by chiral phonons}},\ }\href
  {https://doi.org/10.1038/s41567-025-03134-x} {\bibfield  {journal} {\bibinfo
  {journal} {Nature Physics}\ }\textbf {\bibinfo {volume} {22}},\ \bibinfo
  {pages} {245} (\bibinfo {year} {2026})}\BibitemShut {NoStop}%
\bibitem [{\citenamefont {Ren}\ \emph {et~al.}(2021)\citenamefont {Ren},
  \citenamefont {Xiao}, \citenamefont {Saparov},\ and\ \citenamefont
  {Niu}}]{Ren2021}%
  \BibitemOpen
  \bibfield  {author} {\bibinfo {author} {\bibfnamefont {Y.}~\bibnamefont
  {Ren}}, \bibinfo {author} {\bibfnamefont {C.}~\bibnamefont {Xiao}}, \bibinfo
  {author} {\bibfnamefont {D.}~\bibnamefont {Saparov}},\ and\ \bibinfo {author}
  {\bibfnamefont {Q.}~\bibnamefont {Niu}},\ }\bibfield  {title} {\bibinfo
  {title} {{Phonon Magnetic Moment from Electronic Topological
  Magnetization}},\ }\href {https://doi.org/10.1103/PhysRevLett.127.186403}
  {\bibfield  {journal} {\bibinfo  {journal} {Phys. Rev. Lett.}\ }\textbf
  {\bibinfo {volume} {127}},\ \bibinfo {pages} {186403} (\bibinfo {year}
  {2021})}\BibitemShut {NoStop}%
\bibitem [{\citenamefont {Luo}\ \emph {et~al.}(2023)\citenamefont {Luo},
  \citenamefont {Lin}, \citenamefont {Zhang}, \citenamefont {Chen},
  \citenamefont {Blackert}, \citenamefont {Xu}, \citenamefont {Yakobson},\ and\
  \citenamefont {Zhu}}]{luo2023}%
  \BibitemOpen
  \bibfield  {author} {\bibinfo {author} {\bibfnamefont {J.}~\bibnamefont
  {Luo}}, \bibinfo {author} {\bibfnamefont {T.}~\bibnamefont {Lin}}, \bibinfo
  {author} {\bibfnamefont {J.}~\bibnamefont {Zhang}}, \bibinfo {author}
  {\bibfnamefont {X.}~\bibnamefont {Chen}}, \bibinfo {author} {\bibfnamefont
  {E.~R.}\ \bibnamefont {Blackert}}, \bibinfo {author} {\bibfnamefont
  {R.}~\bibnamefont {Xu}}, \bibinfo {author} {\bibfnamefont {B.~I.}\
  \bibnamefont {Yakobson}},\ and\ \bibinfo {author} {\bibfnamefont
  {H.}~\bibnamefont {Zhu}},\ }\bibfield  {title} {\bibinfo {title} {{Large
  effective magnetic fields from chiral phonons in rare-earth halides}},\
  }\href {https://doi.org/10.1126/science.adi9601} {\bibfield  {journal}
  {\bibinfo  {journal} {Science}\ }\textbf {\bibinfo {volume} {382}},\ \bibinfo
  {pages} {698} (\bibinfo {year} {2023})}\BibitemShut {NoStop}%
\bibitem [{\citenamefont {Zhang}\ \emph
  {et~al.}(2025{\natexlab{a}})\citenamefont {Zhang}, \citenamefont
  {Peshcherenko}, \citenamefont {Yang}, \citenamefont {Ward}, \citenamefont
  {Raghuvanshi}, \citenamefont {Lindsay}, \citenamefont {Felser}, \citenamefont
  {Zhang}, \citenamefont {Yan},\ and\ \citenamefont {Miao}}]{Zhang2025}%
  \BibitemOpen
  \bibfield  {author} {\bibinfo {author} {\bibfnamefont {H.}~\bibnamefont
  {Zhang}}, \bibinfo {author} {\bibfnamefont {N.}~\bibnamefont {Peshcherenko}},
  \bibinfo {author} {\bibfnamefont {F.}~\bibnamefont {Yang}}, \bibinfo {author}
  {\bibfnamefont {T.~Z.}\ \bibnamefont {Ward}}, \bibinfo {author}
  {\bibfnamefont {P.}~\bibnamefont {Raghuvanshi}}, \bibinfo {author}
  {\bibfnamefont {L.}~\bibnamefont {Lindsay}}, \bibinfo {author} {\bibfnamefont
  {C.}~\bibnamefont {Felser}}, \bibinfo {author} {\bibfnamefont
  {Y.}~\bibnamefont {Zhang}}, \bibinfo {author} {\bibfnamefont {J.-Q.}\
  \bibnamefont {Yan}},\ and\ \bibinfo {author} {\bibfnamefont {H.}~\bibnamefont
  {Miao}},\ }\bibfield  {title} {\bibinfo {title} {{Measurement of phonon
  angular momentum}},\ }\href {https://doi.org/10.1038/s41567-025-02952-3}
  {\bibfield  {journal} {\bibinfo  {journal} {Nature Physics}\ }\textbf
  {\bibinfo {volume} {21}},\ \bibinfo {pages} {1387} (\bibinfo {year}
  {2025}{\natexlab{a}})}\BibitemShut {NoStop}%
\bibitem [{\citenamefont {Zhang}\ \emph {et~al.}(2023)\citenamefont {Zhang},
  \citenamefont {Huang}, \citenamefont {Pan}, \citenamefont {Du}, \citenamefont
  {Zhang},\ and\ \citenamefont {Murakami}}]{ZhangTiantian2023}%
  \BibitemOpen
  \bibfield  {author} {\bibinfo {author} {\bibfnamefont {T.}~\bibnamefont
  {Zhang}}, \bibinfo {author} {\bibfnamefont {Z.}~\bibnamefont {Huang}},
  \bibinfo {author} {\bibfnamefont {Z.}~\bibnamefont {Pan}}, \bibinfo {author}
  {\bibfnamefont {L.}~\bibnamefont {Du}}, \bibinfo {author} {\bibfnamefont
  {G.}~\bibnamefont {Zhang}},\ and\ \bibinfo {author} {\bibfnamefont
  {S.}~\bibnamefont {Murakami}},\ }\bibfield  {title} {\bibinfo {title} {{Weyl
  Phonons in Chiral Crystals}},\ }\href
  {https://doi.org/10.1021/acs.nanolett.3c02132} {\bibfield  {journal}
  {\bibinfo  {journal} {Nano Letters}\ }\textbf {\bibinfo {volume} {23}},\
  \bibinfo {pages} {7561} (\bibinfo {year} {2023})}\BibitemShut {NoStop}%
\bibitem [{\citenamefont {Lovesey}(1984)}]{Lovesey1984}%
  \BibitemOpen
  \bibfield  {author} {\bibinfo {author} {\bibfnamefont {S.~W.}\ \bibnamefont
  {Lovesey}},\ }\href@noop {} {\emph {\bibinfo {title} {{Theory of Neutron
  Scattering from Condensed Matter}}}},\ Vol.~\bibinfo {volume} {1}\ (\bibinfo
  {publisher} {Clarendon Press},\ \bibinfo {address} {Oxford},\ \bibinfo {year}
  {1984})\BibitemShut {NoStop}%
\bibitem [{\citenamefont {Powell}\ and\ \citenamefont
  {Martel}(1975)}]{Powell1975}%
  \BibitemOpen
  \bibfield  {author} {\bibinfo {author} {\bibfnamefont {B.}~\bibnamefont
  {Powell}}\ and\ \bibinfo {author} {\bibfnamefont {P.}~\bibnamefont
  {Martel}},\ }\bibfield  {title} {\bibinfo {title} {{The lattice dynamics of
  tellurium}},\ }\href
  {https://doi.org/https://doi.org/10.1016/0022-3697(75)90205-X} {\bibfield
  {journal} {\bibinfo  {journal} {Journal of Physics and Chemistry of Solids}\
  }\textbf {\bibinfo {volume} {36}},\ \bibinfo {pages} {1287} (\bibinfo {year}
  {1975})}\BibitemShut {NoStop}%
\bibitem [{\citenamefont {Andriushin}\ \emph {et~al.}(2023)\citenamefont
  {Andriushin}, \citenamefont {Sukhanov}, \citenamefont {Korshunov},
  \citenamefont {Pavlovskii}, \citenamefont {Rahn},\ and\ \citenamefont
  {Nikitin}}]{Andriushin2023}%
  \BibitemOpen
  \bibfield  {author} {\bibinfo {author} {\bibfnamefont {N.~D.}\ \bibnamefont
  {Andriushin}}, \bibinfo {author} {\bibfnamefont {A.~S.}\ \bibnamefont
  {Sukhanov}}, \bibinfo {author} {\bibfnamefont {A.~N.}\ \bibnamefont
  {Korshunov}}, \bibinfo {author} {\bibfnamefont {M.~S.}\ \bibnamefont
  {Pavlovskii}}, \bibinfo {author} {\bibfnamefont {M.~C.}\ \bibnamefont
  {Rahn}},\ and\ \bibinfo {author} {\bibfnamefont {S.~E.}\ \bibnamefont
  {Nikitin}},\ }\bibfield  {title} {\bibinfo {title} {{Phonon Topology and
  Winding of Spectral Weight in Graphite}},\ }\href
  {https://doi.org/10.1103/PhysRevLett.131.246601} {\bibfield  {journal}
  {\bibinfo  {journal} {Phys. Rev. Lett.}\ }\textbf {\bibinfo {volume} {131}},\
  \bibinfo {pages} {246601} (\bibinfo {year} {2023})}\BibitemShut {NoStop}%
\bibitem [{\citenamefont {Jin}\ \emph {et~al.}(2022)\citenamefont {Jin},
  \citenamefont {Hu}, \citenamefont {Liu}, \citenamefont {Li}, \citenamefont
  {Zhang}, \citenamefont {Iida}, \citenamefont {Kamazawa}, \citenamefont
  {Kolesnikov}, \citenamefont {Stone}, \citenamefont {Zhang}, \citenamefont
  {Chen}, \citenamefont {Wang}, \citenamefont {Zaliznyak}, \citenamefont
  {Tranquada}, \citenamefont {Fang},\ and\ \citenamefont {Li}}]{Jin2022}%
  \BibitemOpen
  \bibfield  {author} {\bibinfo {author} {\bibfnamefont {Z.}~\bibnamefont
  {Jin}}, \bibinfo {author} {\bibfnamefont {B.}~\bibnamefont {Hu}}, \bibinfo
  {author} {\bibfnamefont {Y.}~\bibnamefont {Liu}}, \bibinfo {author}
  {\bibfnamefont {Y.}~\bibnamefont {Li}}, \bibinfo {author} {\bibfnamefont
  {T.}~\bibnamefont {Zhang}}, \bibinfo {author} {\bibfnamefont
  {K.}~\bibnamefont {Iida}}, \bibinfo {author} {\bibfnamefont {K.}~\bibnamefont
  {Kamazawa}}, \bibinfo {author} {\bibfnamefont {A.~I.}\ \bibnamefont
  {Kolesnikov}}, \bibinfo {author} {\bibfnamefont {M.~B.}\ \bibnamefont
  {Stone}}, \bibinfo {author} {\bibfnamefont {X.}~\bibnamefont {Zhang}},
  \bibinfo {author} {\bibfnamefont {H.}~\bibnamefont {Chen}}, \bibinfo {author}
  {\bibfnamefont {Y.}~\bibnamefont {Wang}}, \bibinfo {author} {\bibfnamefont
  {I.~A.}\ \bibnamefont {Zaliznyak}}, \bibinfo {author} {\bibfnamefont {J.~M.}\
  \bibnamefont {Tranquada}}, \bibinfo {author} {\bibfnamefont {C.}~\bibnamefont
  {Fang}},\ and\ \bibinfo {author} {\bibfnamefont {Y.}~\bibnamefont {Li}},\
  }\bibfield  {title} {\bibinfo {title} {{Chern numbers of topological phonon
  band crossing determined with inelastic neutron scattering}},\ }\href
  {https://doi.org/10.1103/PhysRevB.106.224304} {\bibfield  {journal} {\bibinfo
   {journal} {Phys. Rev. B}\ }\textbf {\bibinfo {volume} {106}},\ \bibinfo
  {pages} {224304} (\bibinfo {year} {2022})}\BibitemShut {NoStop}%
\bibitem [{\citenamefont {Zhang}\ \emph
  {et~al.}(2025{\natexlab{b}})\citenamefont {Zhang}, \citenamefont {Liu},
  \citenamefont {Miao},\ and\ \citenamefont
  {Murakami}}]{ZhangTiantian2025review}%
  \BibitemOpen
  \bibfield  {author} {\bibinfo {author} {\bibfnamefont {T.}~\bibnamefont
  {Zhang}}, \bibinfo {author} {\bibfnamefont {Y.}~\bibnamefont {Liu}}, \bibinfo
  {author} {\bibfnamefont {H.}~\bibnamefont {Miao}},\ and\ \bibinfo {author}
  {\bibfnamefont {S.}~\bibnamefont {Murakami}},\ }\bibfield  {title} {\bibinfo
  {title} {Advances in phonons: From band topology to phonon chirality},\
  }\href@noop {} {\bibfield  {journal} {\bibinfo  {journal} {arXiv preprint}\ }
  (\bibinfo {year} {2025}{\natexlab{b}})},\ \Eprint
  {https://arxiv.org/abs/2505.06179} {arXiv:2505.06179} \BibitemShut {NoStop}%
\bibitem [{\citenamefont {Li}\ \emph {et~al.}(2021)\citenamefont {Li},
  \citenamefont {Zhang}, \citenamefont {Said}, \citenamefont {Fu},
  \citenamefont {Fabbris}, \citenamefont {Mazzone}, \citenamefont {Zhang},
  \citenamefont {Lapano}, \citenamefont {Lee}, \citenamefont {Lei},
  \citenamefont {Dean}, \citenamefont {Murakami},\ and\ \citenamefont
  {Miao}}]{Li2021}%
  \BibitemOpen
  \bibfield  {author} {\bibinfo {author} {\bibfnamefont {H.}~\bibnamefont
  {Li}}, \bibinfo {author} {\bibfnamefont {T.}~\bibnamefont {Zhang}}, \bibinfo
  {author} {\bibfnamefont {A.}~\bibnamefont {Said}}, \bibinfo {author}
  {\bibfnamefont {Y.}~\bibnamefont {Fu}}, \bibinfo {author} {\bibfnamefont
  {G.}~\bibnamefont {Fabbris}}, \bibinfo {author} {\bibfnamefont {D.~G.}\
  \bibnamefont {Mazzone}}, \bibinfo {author} {\bibfnamefont {J.}~\bibnamefont
  {Zhang}}, \bibinfo {author} {\bibfnamefont {J.}~\bibnamefont {Lapano}},
  \bibinfo {author} {\bibfnamefont {H.~N.}\ \bibnamefont {Lee}}, \bibinfo
  {author} {\bibfnamefont {H.~C.}\ \bibnamefont {Lei}}, \bibinfo {author}
  {\bibfnamefont {M.~P.~M.}\ \bibnamefont {Dean}}, \bibinfo {author}
  {\bibfnamefont {S.}~\bibnamefont {Murakami}},\ and\ \bibinfo {author}
  {\bibfnamefont {H.}~\bibnamefont {Miao}},\ }\bibfield  {title} {\bibinfo
  {title} {{Observation of a chiral wave function in the twofold-degenerate
  quadruple Weyl system BaPtGe}},\ }\href
  {https://doi.org/10.1103/PhysRevB.103.184301} {\bibfield  {journal} {\bibinfo
   {journal} {Phys. Rev. B}\ }\textbf {\bibinfo {volume} {103}},\ \bibinfo
  {pages} {184301} (\bibinfo {year} {2021})}\BibitemShut {NoStop}%
\bibitem [{\citenamefont {Wu}\ \emph {et~al.}(2026)\citenamefont {Wu},
  \citenamefont {Oka}, \citenamefont {Murakami},\ and\ \citenamefont
  {Zhang}}]{wu2026}%
  \BibitemOpen
  \bibfield  {author} {\bibinfo {author} {\bibfnamefont {C.}~\bibnamefont
  {Wu}}, \bibinfo {author} {\bibfnamefont {T.}~\bibnamefont {Oka}}, \bibinfo
  {author} {\bibfnamefont {S.}~\bibnamefont {Murakami}},\ and\ \bibinfo
  {author} {\bibfnamefont {T.}~\bibnamefont {Zhang}},\ }\href
  {https://arxiv.org/abs/2601.13963} {\bibinfo {title} {{Direct probing the
  quantum geometric tensor for bosonic collective excitations}}} (\bibinfo
  {year} {2026})\BibitemShut {NoStop}%
\bibitem [{\citenamefont {Yang}\ \emph {et~al.}(2025)\citenamefont {Yang},
  \citenamefont {Zhu}, \citenamefont {Steigleder}, \citenamefont {Liu},
  \citenamefont {Liu}, \citenamefont {Qiu}, \citenamefont {Zhang},\ and\
  \citenamefont {Dressel}}]{Yang2025}%
  \BibitemOpen
  \bibfield  {author} {\bibinfo {author} {\bibfnamefont {R.}~\bibnamefont
  {Yang}}, \bibinfo {author} {\bibfnamefont {Y.-Y.}\ \bibnamefont {Zhu}},
  \bibinfo {author} {\bibfnamefont {M.}~\bibnamefont {Steigleder}}, \bibinfo
  {author} {\bibfnamefont {Y.-C.}\ \bibnamefont {Liu}}, \bibinfo {author}
  {\bibfnamefont {C.-C.}\ \bibnamefont {Liu}}, \bibinfo {author} {\bibfnamefont
  {X.-G.}\ \bibnamefont {Qiu}}, \bibinfo {author} {\bibfnamefont
  {T.}~\bibnamefont {Zhang}},\ and\ \bibinfo {author} {\bibfnamefont
  {M.}~\bibnamefont {Dressel}},\ }\bibfield  {title} {\bibinfo {title}
  {{Inherent Circular Dichroism of Phonons in Magnetic Weyl Semimetal
  ${\mathrm{Co}}_{3}{\text{Sn}}_{2}{\mathrm{S}}_{2}$}},\ }\href
  {https://doi.org/10.1103/PhysRevLett.134.196905} {\bibfield  {journal}
  {\bibinfo  {journal} {Phys. Rev. Lett.}\ }\textbf {\bibinfo {volume} {134}},\
  \bibinfo {pages} {196905} (\bibinfo {year} {2025})}\BibitemShut {NoStop}%
\bibitem [{\citenamefont {Bao}\ \emph {et~al.}(2026)\citenamefont {Bao},
  \citenamefont {Liao}, \citenamefont {Huang}, \citenamefont {Shangguan},
  \citenamefont {Ma}, \citenamefont {Zhang}, \citenamefont {Cheng},
  \citenamefont {Xu}, \citenamefont {Song}, \citenamefont {Dong}, \citenamefont
  {Wu}, \citenamefont {Kajimoto}, \citenamefont {Nakamura}, \citenamefont
  {Fennell}, \citenamefont {Khalyavin},\ and\ \citenamefont {Wen}}]{Bao2026}%
  \BibitemOpen
  \bibfield  {author} {\bibinfo {author} {\bibfnamefont {S.}~\bibnamefont
  {Bao}}, \bibinfo {author} {\bibfnamefont {J.}~\bibnamefont {Liao}}, \bibinfo
  {author} {\bibfnamefont {Z.}~\bibnamefont {Huang}}, \bibinfo {author}
  {\bibfnamefont {Y.}~\bibnamefont {Shangguan}}, \bibinfo {author}
  {\bibfnamefont {Z.}~\bibnamefont {Ma}}, \bibinfo {author} {\bibfnamefont
  {B.}~\bibnamefont {Zhang}}, \bibinfo {author} {\bibfnamefont
  {S.}~\bibnamefont {Cheng}}, \bibinfo {author} {\bibfnamefont
  {H.}~\bibnamefont {Xu}}, \bibinfo {author} {\bibfnamefont {Z.}~\bibnamefont
  {Song}}, \bibinfo {author} {\bibfnamefont {S.}~\bibnamefont {Dong}}, \bibinfo
  {author} {\bibfnamefont {M.}~\bibnamefont {Wu}}, \bibinfo {author}
  {\bibfnamefont {R.}~\bibnamefont {Kajimoto}}, \bibinfo {author}
  {\bibfnamefont {M.}~\bibnamefont {Nakamura}}, \bibinfo {author}
  {\bibfnamefont {T.}~\bibnamefont {Fennell}}, \bibinfo {author} {\bibfnamefont
  {D.}~\bibnamefont {Khalyavin}},\ and\ \bibinfo {author} {\bibfnamefont
  {J.}~\bibnamefont {Wen}},\ }\bibfield  {title} {\bibinfo {title} {{Magnetic
  Signature of Chiral Phonons Revealed by Neutron Spectroscopy in Ferrimagnetic
  ${\mathrm{Fe}}_{1.75}{\mathrm{Zn}}_{0.25}{\mathrm{Mo}}_{3}{\mathrm{O}}_{8}$}},\
  }\href {https://doi.org/10.1103/pq5m-32wj} {\bibfield  {journal} {\bibinfo
  {journal} {Phys. Rev. Lett.}\ }\textbf {\bibinfo {volume} {136}},\ \bibinfo
  {pages} {096502} (\bibinfo {year} {2026})}\BibitemShut {NoStop}%
\bibitem [{\citenamefont {Zhang}\ \emph
  {et~al.}(2025{\natexlab{c}})\citenamefont {Zhang}, \citenamefont {Murakami},\
  and\ \citenamefont {Miao}}]{ZhangTiantian2025}%
  \BibitemOpen
  \bibfield  {author} {\bibinfo {author} {\bibfnamefont {T.}~\bibnamefont
  {Zhang}}, \bibinfo {author} {\bibfnamefont {S.}~\bibnamefont {Murakami}},\
  and\ \bibinfo {author} {\bibfnamefont {H.}~\bibnamefont {Miao}},\ }\bibfield
  {title} {\bibinfo {title} {{Weyl phonons: the connection of topology and
  chirality}},\ }\href {https://doi.org/10.1038/s41467-025-58913-0} {\bibfield
  {journal} {\bibinfo  {journal} {Nat. Commun.}\ }\textbf {\bibinfo {volume}
  {16}},\ \bibinfo {pages} {3560} (\bibinfo {year}
  {2025}{\natexlab{c}})}\BibitemShut {NoStop}%
\bibitem [{\citenamefont {Yang}\ \emph {et~al.}(2026)\citenamefont {Yang},
  \citenamefont {Xiao}, \citenamefont {Mao}, \citenamefont {Li}, \citenamefont
  {Wang}, \citenamefont {Deng}, \citenamefont {Tang}, \citenamefont {Song},
  \citenamefont {Li}, \citenamefont {Yuan}, \citenamefont {Shi},\ and\
  \citenamefont {Xu}}]{Yang2026}%
  \BibitemOpen
  \bibfield  {author} {\bibinfo {author} {\bibfnamefont {Y.}~\bibnamefont
  {Yang}}, \bibinfo {author} {\bibfnamefont {Z.}~\bibnamefont {Xiao}}, \bibinfo
  {author} {\bibfnamefont {Y.}~\bibnamefont {Mao}}, \bibinfo {author}
  {\bibfnamefont {Z.}~\bibnamefont {Li}}, \bibinfo {author} {\bibfnamefont
  {Z.}~\bibnamefont {Wang}}, \bibinfo {author} {\bibfnamefont {T.}~\bibnamefont
  {Deng}}, \bibinfo {author} {\bibfnamefont {Y.}~\bibnamefont {Tang}}, \bibinfo
  {author} {\bibfnamefont {Z.-D.}\ \bibnamefont {Song}}, \bibinfo {author}
  {\bibfnamefont {Y.}~\bibnamefont {Li}}, \bibinfo {author} {\bibfnamefont
  {H.}~\bibnamefont {Yuan}}, \bibinfo {author} {\bibfnamefont {M.}~\bibnamefont
  {Shi}},\ and\ \bibinfo {author} {\bibfnamefont {Y.}~\bibnamefont {Xu}},\
  }\bibfield  {title} {\bibinfo {title} {{Symmetry-guided catalogue of chiral
  phonon materials}},\ }\href {https://doi.org/10.1038/s41567-026-03260-0}
  {\bibfield  {journal} {\bibinfo  {journal} {Nature Physics}\ }\textbf
  {\bibinfo {volume} {22}},\ \bibinfo {pages} {884} (\bibinfo {year}
  {2026})}\BibitemShut {NoStop}%
\bibitem [{\citenamefont {{Piovano, Andrea}}\ and\ \citenamefont {{Ivanov,
  Alexandre}}(2023)}]{in8}%
  \BibitemOpen
  \bibfield  {author} {\bibinfo {author} {\bibnamefont {{Piovano, Andrea}}}\
  and\ \bibinfo {author} {\bibnamefont {{Ivanov, Alexandre}}},\ }\bibfield
  {title} {\bibinfo {title} {{The TAS-IN8 upgrade: Towards the limit of a
  three-axis spectrometer performance}},\ }\href
  {https://doi.org/10.1051/epjconf/202328603011} {\bibfield  {journal}
  {\bibinfo  {journal} {EPJ Web Conf.}\ }\textbf {\bibinfo {volume} {286}},\
  \bibinfo {pages} {03011} (\bibinfo {year} {2023})}\BibitemShut {NoStop}%
\bibitem [{\citenamefont {{Hennion, B.}}(2010)}]{Hennion2010}%
  \BibitemOpen
  \bibfield  {author} {\bibinfo {author} {\bibnamefont {{Hennion, B.}}},\
  }\bibfield  {title} {\bibinfo {title} {{La diffusion inélastique des
  neutrons sur monocristal. Le spectrométre 3-axes}},\ }\href
  {https://doi.org/10.1051/sfn/2010005} {\bibfield  {journal} {\bibinfo
  {journal} {JDN}\ }\textbf {\bibinfo {volume} {10}},\ \bibinfo {pages} {357}
  (\bibinfo {year} {2010})}\BibitemShut {NoStop}%
\bibitem [{\citenamefont {Giannozzi}\ \emph {et~al.}(2017)\citenamefont
  {Giannozzi}, \citenamefont {Andreussi}, \citenamefont {Brumme}, \citenamefont
  {Bunau}, \citenamefont {Buongiorno~Nardelli}, \citenamefont {Calandra},
  \citenamefont {Car}, \citenamefont {Cavazzoni}, \citenamefont {Ceresoli},
  \citenamefont {Cococcioni} \emph {et~al.}}]{Giannozzi2017}%
  \BibitemOpen
  \bibfield  {author} {\bibinfo {author} {\bibfnamefont {P.}~\bibnamefont
  {Giannozzi}}, \bibinfo {author} {\bibfnamefont {O.}~\bibnamefont
  {Andreussi}}, \bibinfo {author} {\bibfnamefont {T.}~\bibnamefont {Brumme}},
  \bibinfo {author} {\bibfnamefont {O.}~\bibnamefont {Bunau}}, \bibinfo
  {author} {\bibfnamefont {M.}~\bibnamefont {Buongiorno~Nardelli}}, \bibinfo
  {author} {\bibfnamefont {M.}~\bibnamefont {Calandra}}, \bibinfo {author}
  {\bibfnamefont {R.}~\bibnamefont {Car}}, \bibinfo {author} {\bibfnamefont
  {C.}~\bibnamefont {Cavazzoni}}, \bibinfo {author} {\bibfnamefont
  {D.}~\bibnamefont {Ceresoli}}, \bibinfo {author} {\bibfnamefont
  {M.}~\bibnamefont {Cococcioni}}, \emph {et~al.},\ }\bibfield  {title}
  {\bibinfo {title} {{Advanced capabilities for materials modelling with
  Quantum ESPRESSO}},\ }\href {https://doi.org/10.1088/1361-648X/aa8f79}
  {\bibfield  {journal} {\bibinfo  {journal} {Journal of Physics: Condensed
  Matter}\ }\textbf {\bibinfo {volume} {29}},\ \bibinfo {pages} {465901}
  (\bibinfo {year} {2017})}\BibitemShut {NoStop}%
\bibitem [{\citenamefont {Baroni}\ \emph {et~al.}(2001)\citenamefont {Baroni},
  \citenamefont {de~Gironcoli}, \citenamefont {Dal~Corso},\ and\ \citenamefont
  {Giannozzi}}]{baroni2001dfpt}%
  \BibitemOpen
  \bibfield  {author} {\bibinfo {author} {\bibfnamefont {S.}~\bibnamefont
  {Baroni}}, \bibinfo {author} {\bibfnamefont {S.}~\bibnamefont
  {de~Gironcoli}}, \bibinfo {author} {\bibfnamefont {A.}~\bibnamefont
  {Dal~Corso}},\ and\ \bibinfo {author} {\bibfnamefont {P.}~\bibnamefont
  {Giannozzi}},\ }\bibfield  {title} {\bibinfo {title} {{Phonons and related
  crystal properties from density-functional perturbation theory}},\ }\href
  {https://doi.org/10.1103/RevModPhys.73.515} {\bibfield  {journal} {\bibinfo
  {journal} {Rev. Mod. Phys.}\ }\textbf {\bibinfo {volume} {73}},\ \bibinfo
  {pages} {515} (\bibinfo {year} {2001})}\BibitemShut {NoStop}%
\bibitem [{\citenamefont {Becke}(1986)}]{becke1986}%
  \BibitemOpen
  \bibfield  {author} {\bibinfo {author} {\bibfnamefont {A.~D.}\ \bibnamefont
  {Becke}},\ }\bibfield  {title} {\bibinfo {title} {{On the large‐gradient
  behavior of the density functional exchange energy}},\ }\href
  {https://doi.org/10.1063/1.451353} {\bibfield  {journal} {\bibinfo  {journal}
  {The Journal of Chemical Physics}\ }\textbf {\bibinfo {volume} {85}},\
  \bibinfo {pages} {7184} (\bibinfo {year} {1986})}\BibitemShut {NoStop}%
\bibitem [{\citenamefont {Hamada}(2014)}]{hamada2014}%
  \BibitemOpen
  \bibfield  {author} {\bibinfo {author} {\bibfnamefont {I.}~\bibnamefont
  {Hamada}},\ }\bibfield  {title} {\bibinfo {title} {{van der Waals density
  functional made accurate}},\ }\href
  {https://doi.org/10.1103/PhysRevB.89.121103} {\bibfield  {journal} {\bibinfo
  {journal} {Phys. Rev. B}\ }\textbf {\bibinfo {volume} {89}},\ \bibinfo
  {pages} {121103(R)} (\bibinfo {year} {2014})}\BibitemShut {NoStop}%
\bibitem [{\citenamefont {Perdew}\ and\ \citenamefont {Zunger}(1981)}]{pz1981}%
  \BibitemOpen
  \bibfield  {author} {\bibinfo {author} {\bibfnamefont {J.~P.}\ \bibnamefont
  {Perdew}}\ and\ \bibinfo {author} {\bibfnamefont {A.}~\bibnamefont
  {Zunger}},\ }\bibfield  {title} {\bibinfo {title} {{Self-interaction
  correction to density-functional approximations for many-electron systems}},\
  }\href {https://doi.org/10.1103/PhysRevB.23.5048} {\bibfield  {journal}
  {\bibinfo  {journal} {Phys. Rev. B}\ }\textbf {\bibinfo {volume} {23}},\
  \bibinfo {pages} {5048} (\bibinfo {year} {1981})}\BibitemShut {NoStop}%
\bibitem [{\citenamefont {Bl\"ochl}(1994)}]{Bloch1994}%
  \BibitemOpen
  \bibfield  {author} {\bibinfo {author} {\bibfnamefont {P.~E.}\ \bibnamefont
  {Bl\"ochl}},\ }\bibfield  {title} {\bibinfo {title} {{Projector
  augmented-wave method}},\ }\href {https://doi.org/10.1103/PhysRevB.50.17953}
  {\bibfield  {journal} {\bibinfo  {journal} {Phys. Rev. B}\ }\textbf {\bibinfo
  {volume} {50}},\ \bibinfo {pages} {17953} (\bibinfo {year}
  {1994})}\BibitemShut {NoStop}%
\bibitem [{dat(2026{\natexlab{a}})}]{data_IN20}%
  \BibitemOpen
  \href {https://doi.ill.fr/10.5291/ILL-DATA.7-01-682} {\bibfield  {journal}
  {\bibinfo  {journal} {https://doi.ill.fr/10.5291/ILL-DATA.7-01-682}\ }
  (\bibinfo {year} {2026}{\natexlab{a}})}\BibitemShut {NoStop}%
\bibitem [{dat(2026{\natexlab{b}})}]{data_IN8}%
  \BibitemOpen
  \href {https://doi.ill.fr/10.5291/ILL-DATA.7-01-684} {\bibfield  {journal}
  {\bibinfo  {journal} {https://doi.ill.fr/10.5291/ILL-DATA.7-01-684}\ }
  (\bibinfo {year} {2026}{\natexlab{b}})}\BibitemShut {NoStop}%
\end{thebibliography}%

\section*{Author Contributions Statement} 
Inelastic neutron scattering measurements have been done by A.E, N.B, P.B, B.F, M.E, A.I, U.B.H. Experimental data analysis, analytical calculations, and DFT calculations have been carried out by A.E. Manuscript has been written by A.E, N.B and B.F. All authors have contributed to the discussion and revision of the manuscript.

\acknowledgments
We thank Y. Li, G. Rikken and T. Zhang for useful discussions. This work was supported by the Agence Nationale de la Recherche (ANR-25-CE30-5730-01). We also acknowledge financial support from the Fédération Française de Diffusion Neutronique (2FDN). \textit{Ab initio} calculations were performed using the supercomputing resources provided by the TGCC at Commissariat à l'énergie atomique (CEA), under Project AD010917176.

\section*{Competing interests}
 The authors declare no competing financial or non-financial interests.

 \section*{Corresponding authors}
 Correspondence and requests for materials should be addressed to Abdelmajid Elmahjoubi, Nikolaos Biniskos or Beno\^{i}t Fauqu\'e.

\end{document}